\documentclass{svproc}

\usepackage{url}
\usepackage{amsmath}

\usepackage[T1]{fontenc}
\usepackage[utf8]{inputenc}
\usepackage{xcolor}

\usepackage{graphicx}    
\usepackage{float}       
\usepackage{svg}
\usepackage{todonotes}

\usepackage{caption}     
\usepackage{subcaption}  

\usepackage{amsmath,amssymb,amsfonts}
\usepackage{mathrsfs}

\usepackage{booktabs}

\usepackage{array}
\newcommand{\PreserveBackslash}[1]{\let\temp=\\#1\let\\=\temp}
\usepackage{multirow}
\newcolumntype{C}[1]{>{\PreserveBackslash\centering}p{#1}}
\newcolumntype{R}[1]{>{\PreserveBackslash\raggedleft}p{#1}}
\newcolumntype{L}[1]{>{\PreserveBackslash\raggedright}p{#1}}

\begin{document}
\mainmatter              
\title{HotBC: A Data Hotness–Aware Blockchain Storage Mechanism through Off-Chain Offloading}
\titlerunning{HotBC}  
%
\author{Chenchen Yan\inst{1} \and
Zhongming Yao\inst{2} \and
Zhiqiong Wang\inst{1} \and
Kun Hao\inst{3} \and
Yusen Mao\inst{1} \and
Yushuai Li\inst{2} \and
Tianyi Li\inst{2} \and
Junchang Xin\inst{1}\thanks{Corresponding author.}}

\authorrunning{Chenchen Yan et al.}

\institute{Northeastern University, China \and
Aalborg University, Denmark \and
Shenyang University of Technology, China}

\maketitle              

\begin{abstract}  
Blockchain provides data security, transparency, and immuta- bility through the synergy of decentralized ledgers, consensus protocols, and cryptographic primitives.
However, the full-replication strategy incurs high storage overhead. Erasure coding–based sharding mitigates this issue by distributing encoded data across nodes; however, such approaches still face two key challenges: (i) heavy decoding computation at nodes and (ii) inefficient access to sequential data due to lack of hotness-aware scheduling. To address these, we propose HotBC, a data \underline{\textbf{hot}}ness–aware \underline{\textbf{b}}lock\underline{\textbf{c}}hain storage mechanism that leverages off-chain offloading for high throughput and low latency. HotBC partitions data on-chain while offloading decoding and verification off-chain, reducing storage pressure and retrieval latency while ensuring data integrity. Moreover, it introduces a hotness-aware shard mechanism to manage shard replication and placement. Experimental results demonstrate that HotBC outperforms state-of-the-art methods in read/write latency, throughput, and storage efficiency.
\end{abstract}

\section{Introduction}\label{sec:intro}


Blockchain is a distributed ledger technology for managing continuously generated and time-ordered data records. Its core mechanism relies on cryptographic techniques, where transactions or data updates are organized into chronological blocks and linked into a tamper-resistant chain, ensuring trustworthy data storage and transmission. Blockchain can be applied to data provenance~\cite{hu2023spatio,yao2023efficient}, data sharing~\cite{hao2023efficient}, and specific data management scenarios~\cite{li2024authenticated,song2023adgnn}.

\begin{figure}[b]
\centering
\vspace{-5mm}
\begin{subfigure}{0.28\linewidth}
  \includegraphics[width=\textwidth]{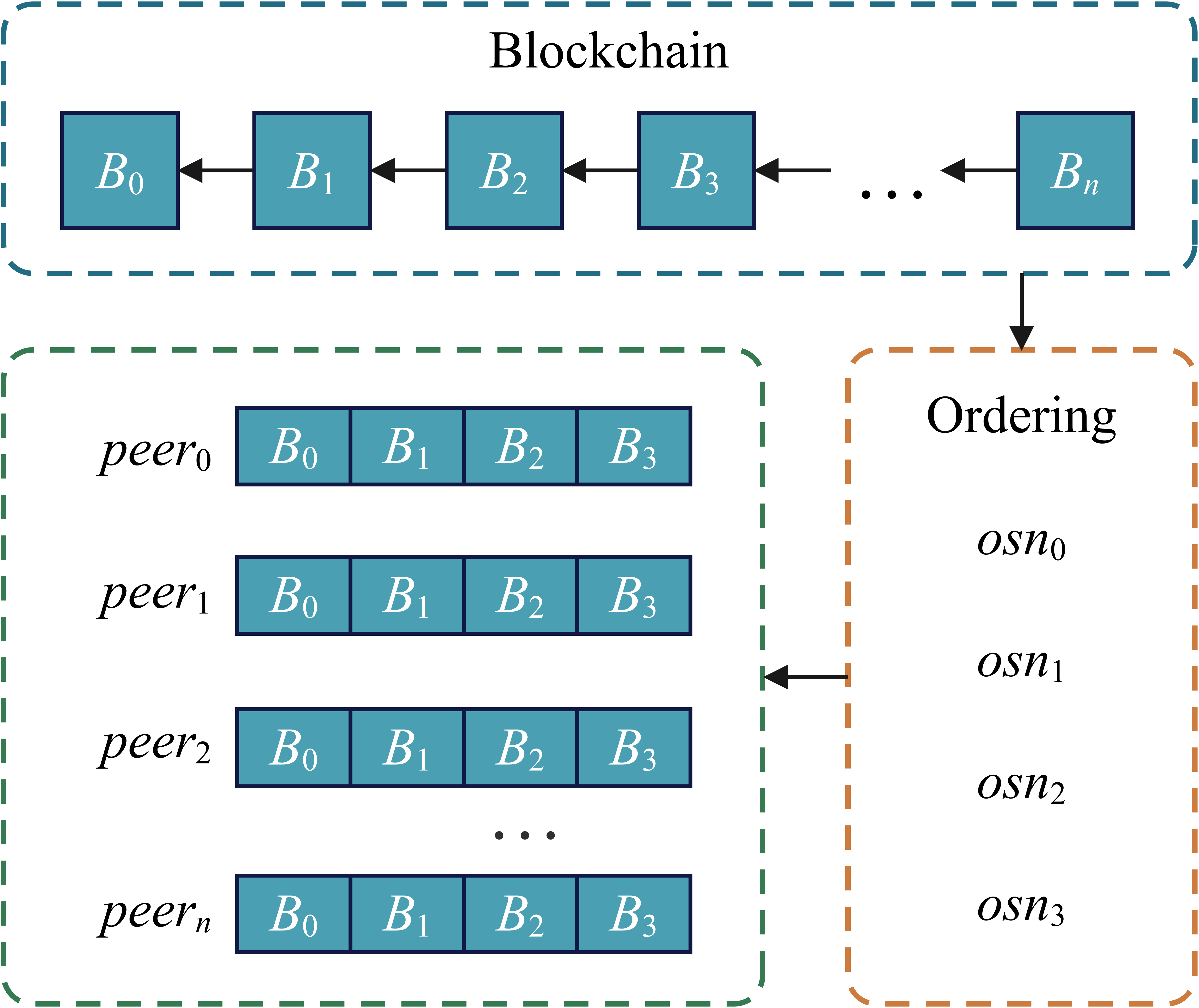}
  \caption{Full replication}
\end{subfigure}
\hfill
\begin{subfigure}{0.28\linewidth}
  \includegraphics[width=\linewidth]{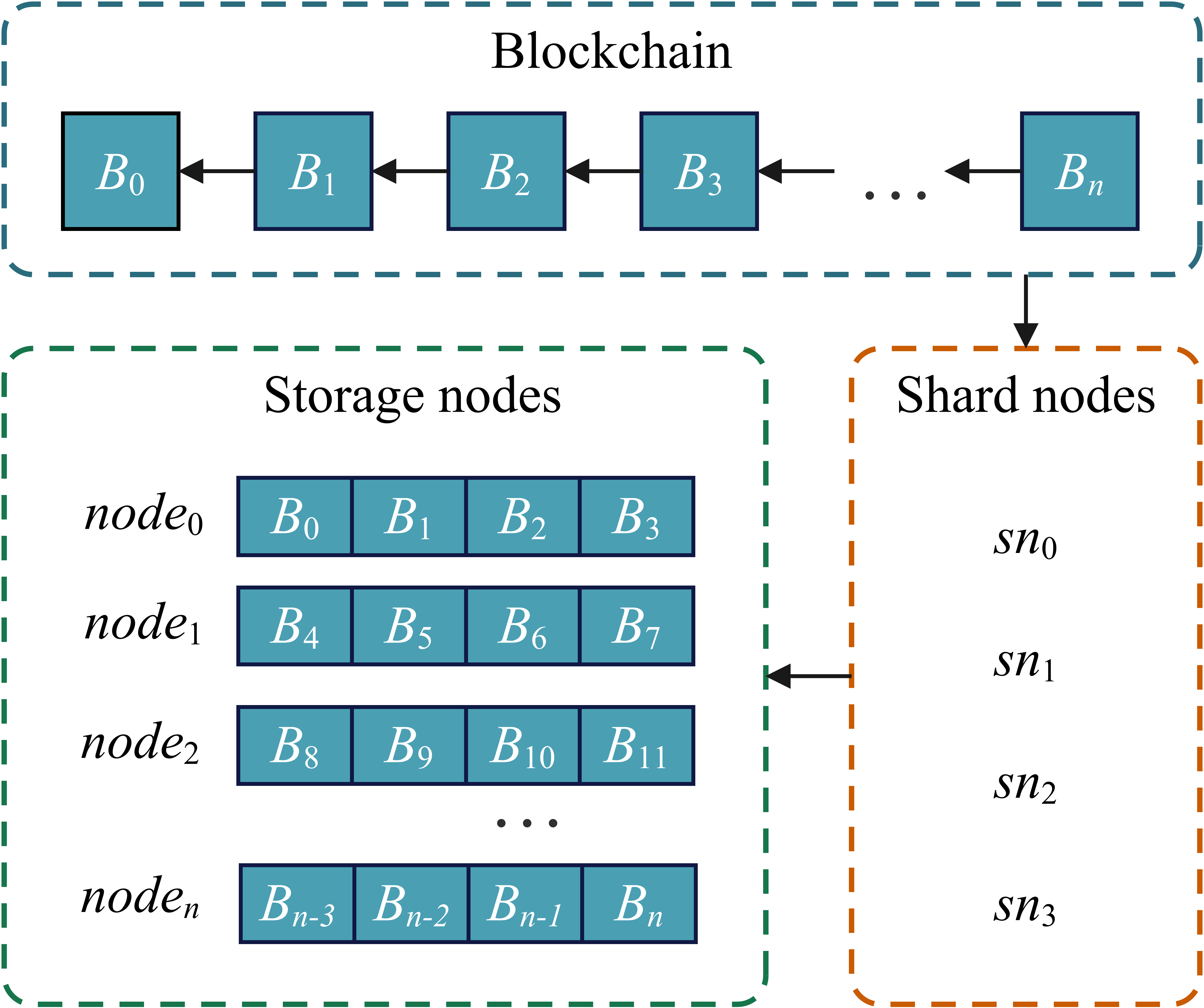}
  \caption{Sharding}
\end{subfigure}
\hfill
\begin{subfigure}{0.275\linewidth}
  \includegraphics[width=\linewidth]{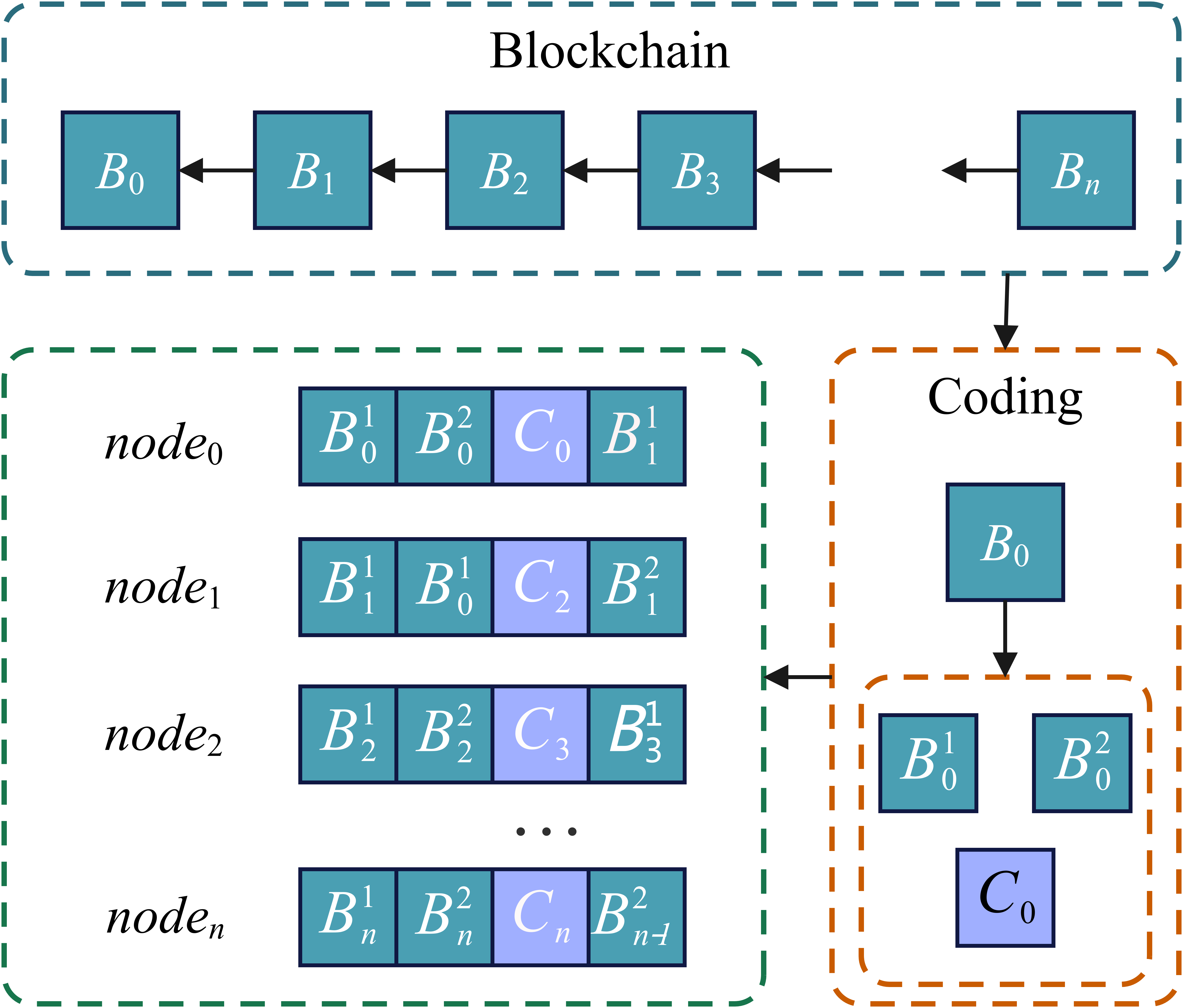}
  \caption{BFT Store}
\end{subfigure}

\caption{Blockchain data storage architecture.}
\vspace{-5mm}
\label{intro}
\end{figure}

Traditional blockchain systems like Hyperledger Fabric~\cite{androulaki2018hyperledger} employ a fully replicated storage architecture, where each node maintains a complete copy of the ledger to ensure data consistency, immutability, and security, as shown in Fig.~\ref{intro}(a).
Transactions are submitted by clients to the blockchain network to package blocks \(\textit{B}_1\),\(\textit{B}_2\), etc. Transactions are simulated by the peer nodes according to the chain code logic. The order nodes \(\textit{osn}_1\), \(\textit{osn}_2\), etc. collect the approved transactions and sort them into blocks, and then distribute the blocks to all peers. Each peer adds the received blocks to its local ledger, resulting in a fully replicated and consistent state across the network. This replication model improves fault tolerance and prevents data tampering by maintaining identical copies of the ledger at all nodes.
However, this method of storage is expensive. As the scale of blockchain data continues to grow (e.g., Bitcoin~\cite{nakamoto2008bitcoin} has exceeded 400 GB and Ethereum~\cite{wood2014ethereum} over 1 TB), full copy replication requires each peer node to have enough storage space, limiting scalability and increasing maintenance~costs.

The mainstream approach adopts sharding~\cite{zamani2018rapidchain} to mitigate the high storage overhead and scalability issues caused by full replication.
As shown in Fig.~\ref{intro}(b), blockchain blocks \(\textit{B}_1\), \(\textit{B}_2\), and \(\textit{B}_3\) are distributed across different shards.  
Each node stores only a portion of the overall data, i.e., a subset of all blocks.  
This design significantly reduces the storage burden on individual nodes and enhances the scalability and efficiency of the network.  
To further improve parallelism, several studies~\cite{qi2020bft,zhang2025dynamic} proposed finer-grained sharding, where each individual block is further partitioned into multiple shards.  
A representative example is BFTStore~\cite{qi2020bft}.  
BFTStore combines erasure coding with a Byzantine Fault Tolerant (BFT) protocol.  
Its core idea is to employ an \((n-2f, 2f)\)-RS erasure coding scheme that encodes data into \(n\) blocks containing \(2f\) parity blocks, which are distributed across different nodes.  
As long as at least \(n-2f\) valid blocks are recovered, the data can be fully reconstructed, tolerating up to \(2f\) faulty or malicious nodes.  
As shown in Fig.~\ref{intro}(c), block \(\textit{B}_0\) in the blockchain is divided by the encoding layer into two data blocks and one parity block, with each peer node storing only a shard of that block.
Although these methods reduce storage costs, they face two major challenges:

1) \emph{How to achieve efficient data queries under sharded storage?}
Current sharded blockchain storage mechanisms mostly employ relatively static shard allocation and data layout strategies, failing to fully reflect the heterogeneous characteristics of data access frequency. For hot data in the blockchain, it's difficult to achieve efficient access by increasing the number of replicas or moving storage positions forward, while for cold data, it's difficult to achieve low-cost storage by reducing replica redundancy or moving storage positions backward. As shown in Fig.~\ref{intro}, three typical storage strategies typically map blocks  \(\textit{B}_1\), \(\textit{B}_2\), \(\textit{B}_3\), etc., in a fixed physical order and store them across different nodes or shards. Under this storage paradigm, retrieving the target block \(\textit{B}_3\) usually requires a sequential scan starting from the beginning of the blockchain until the target is located; simultaneously, different blocks and shards often employ a homogeneous replica allocation method. As the blockchain scales, the query overhead from sequential scanning will continually increase, leading to decreased query performance and increased access latency; furthermore, highly homogeneous redundant storage mechanisms also result in high storage resource consumption, further weakening the system's scalability.

2) \emph{How to mitigate the efficiency limitations in data retrieval caused by decoding?}
Currently, blockchain nodes, limited by computing power, storage resources, and execution environment, are inherently unsuitable for handling complex and demanding BFT decoding tasks. However, in existing BFT-based blockchain storage solutions~\cite{qi2020bft,zhang2025dynamic,du2021partitionchain,qiu2024efficient}, nodes typically must first decode on-chain data before accessing the target data, resulting in significant computational overhead during data access. Off-chain decoding can alleviate resource pressure on on-chain nodes and reduce computational burden during data access to some extent. However, while off-chain decoding effectively reduces on-chain overhead, it introduces the problem of unreliable decoding results. Since off-chain execution is not directly constrained by on-chain consensus mechanisms, the system cannot inherently guarantee the correctness, integrity, and immutability of decoding results. If an off-chain node returns incorrect, expired, or maliciously constructed forged results, it becomes difficult for the on-chain to directly determine their authenticity without an effective verification mechanism. Furthermore, if methods such as re-decoding, full reconstruction, or recalculation are still used to verify off-chain results, the performance gains from off-chain offloading are largely negated, leading to excessively high verification costs and low efficiency.

To address the above challenges, we propose HotBC, a data–hotness–aware blockchain storage framework that integrates an off-chain decoding mechanism with a dynamic shard ordering strategy within nodes. The user reads block \(\textit{B}_1\), its shards $\textit{B}^0_0$, $\textit{B}^1_0$, $\textit{C}$  is decoded on-chain and then passed to the user. The core objective of this approach is to alleviate on-chain storage and computational overhead while ensuring efficient and reliable data retrieval. When a user submits a read request, the node avoids performing full on-chain decoding. Instead, it identifies and transmits only the necessary data shard to an off-chain decoding network, which handles the decoding, reconstructs the original data, and verifies its integrity before delivering the result to the user. 
To further enhance storage efficiency and access performance, a dynamic sharding sorting mechanism is introduced at the node level. This mechanism continuously analyzes access patterns, prioritizing frequently accessed shardings based on usage frequency and relevance. By reorganizing sharding order dynamically, the system minimizes retrieval latency and boosts overall performance.
\setlength{\marginparwidth}{1.25cm}
{
Unlike prior sharding or erasure-coding schemes that mainly optimize data placement while still relying on on-chain decoding, HotBC introduces an orthogonal design that jointly considers on-chain hotness-aware shard organization and off-chain verifiable decoding. The adaptive shard sorting is performed on-chain to prioritize frequently accessed and reliable shards, while the expensive reconstruction process is offloaded from blockchain nodes and verified through lightweight proofs.

This separation makes HotBC different from a simple combination of existing techniques: hotness modeling improves shard access paths, whereas off-chain verifiable decoding reduces computational pressure without weakening correctness. Therefore, HotBC bridges storage optimization and verifiable computation in a coordinated blockchain storage framework.
}
The contributions of this paper are as follows.

\begin{itemize}
\vspace{-2mm}
\item Four data hotness features are extracted during local training to distinguish differences, and dynamic reordering within each node is performed to optimize data retrieval efficiency.
\item  An off-chain offloading mechanism was proposed to reduce the computational pressure by transferring the data shardings to off-chain for decoding, while verifying the correctness of the decoding results and ensuring data security.

\item The proposed method is evaluated using two datasets, and comparative experiments against BFTStore and the full replication approach are conducted. Experimental results demonstrate significant performance improvements achieved by the method.
\vspace{-2mm}
\end{itemize}

The rest of this paper is arranged as follows. Section~\ref{sec:related_work} reviews related work. Section~\ref{sec:preliminaries} covers
preliminaries. Section~\ref{sec:framework} details our approach. Section~\ref{sec:experiments} presents relevant experimental evaluations.
Section~\ref{sec:conclusion}
presents conclusions.
 \vspace{-2mm}
\section{Related Work}\label{sec:related_work}
  \vspace{-2mm}
\subsection{Sharded blockchain }
  \vspace{-1mm}
Scalable data management has been widely studied in many domains~\cite{li2021trace,wu2023sea,li2022evolutionary,li2020compression,yao2025vgq}.
To improve the scalability of blockchain systems, some studies manage raw data off-chain~\cite{yao2025vgq,hao2022efficient}, while others offload indexes to off-chain storage~\cite{yao2023learned}. However, these approaches cannot fundamentally address the inherent storage and scalability limitations of blockchains. In contrast, sharding, a technique widely used in traditional databases, has emerged as an effective strategy for addressing these challenges. Specifically, it partitions data into smaller and more manageable shards, which are then distributed across storage nodes. Several existing studies have adopted this strategy.
For example, {Li et al.}~\cite{li2024hierarchical}enhances storage allocation and scalability in edge computing environments through a multi-level sharding mechanism.{Yu et al.}~\cite{yu2023overshard} introduces a comprehensive sharding protocol with overlapping network structures, effectively reducing storage overhead by distributing state and storage responsibilities among different nodes.
In addition, {Zhen et al.}~\cite{zhen2024dynamic} improves scalability and resilience by dynamically adjusting shard allocations in response to changing network conditions and workload fluctuations. {Furthermore, Li et al.~\cite{liu2022building}systematic surveys have provided comprehensive analyses of existing sharding techniques, offering conceptual frameworks and identifying key research challenges.}

 \vspace{-2.5mm}
\subsection{BFT Store}
 \vspace{-1mm}
{Qi et al.}~\cite{qi2020reliable}
first proposed to use erasure codes instead of full replication storage to greatly reduce the storage cost of nodes.
Wen et al.~\cite{wen2023fine} enable fine-grained blockchain data verification by splitting Merkle authentication paths into independently verifiable shards.
PartitionChain~\cite{du2021partitionchain} reduces communication and computation overhead through fine-grained partitioning and certificateless aggregate signatures, while enhancing system security via credit evaluation. 
{ParallelC-Store~\cite{qiu2024efficient}} enhance system performance and reduce computational complexity by dividing nodes into multiple storage units (SUs) and employing a parallel encoding strategy. 
However, the partitioned storage design of these methods requires frequent data recovery for block access, resulting in longer response times, especially for frequently accessed data.
 \vspace{-2mm}
\section{Preliminaries}\label{sec:preliminaries}
 \vspace{-2mm}
\subsection{Blockchain}

\begin{definition}
A blockchain $BC$ for erasure coding storage is represented as a set of encoded blocks, denoted by $BC = \{B_r \mid r \geq 0\}$, where $B_r$ refers to the $r$-th block in $BC$.
\end{definition}

\begin{definition}
Each block $B_r$ consists of a header and a set of shards:
$
B_r = (S_{\text{header}}, S_{\text{shards}}).
$
The header is represented as:
\begin{equation}
    S_{\text{header}} = (r, \text{hash}(B_{r-1}), t_r, \text{root}_r, \text{metadata}_r, h_r, v_r),
\end{equation}

where  
$r$ is the block index in $BC$,  
$\text{hash}(B_{r-1})$ is the cryptographic hash of the previous block,  
$t_r$ is the creation timestamp,  
$\text{root}_r$ denotes the Merkle root ensuring shard integrity,  
$\text{metadata}_r$ contains parameters of the current erasure coding configuration $(k_r, m_r)$,  
$h_r$ represents the hotness-level indicator, and $v_r$ denotes the verification reference.
\end{definition}

\vspace{-3mm}
{
\begin{definition}
A shard $B_r^{i}$ within the set $S_{\text{shards}}$ is represented as:
\begin{equation}
    B_r^{i} = (\text{index}_i, \text{data}_i, \text{signature}_i)
\end{equation}
where $\text{index}_i$ is the index of the shard within block $B_r$, 
$\text{data}_i$ denotes the data or parity content, 
and $\text{signature}_i$ is the cryptographic signature used to verify the shard's authenticity.

\end{definition}
}

\vspace{-3mm}
\begin{definition}
A transaction $\text{tx}_{r,j}$ embedded in block $B_r$ is defined as:  
$
    \text{tx}_{r,j} = (j, u_{\text{from}}, u_{\text{to}}, S_{\text{value}}, s_{\text{proof}})
$,
where  
$j$ is the index of the transaction within block $B_r$, 
$u_{\text{from}}$ is the sender of the transaction, $u_{\text{to}}$ is the recipient of the transaction,  
$S_{\text{value}}$ is a set of attributes associated with the transaction,  
and $S_{\text{proof}}$ is a cryptographic proof (e.g. a Merkle proof) used to ensure the transaction's inclusion within a specific shard.  
\end{definition}

\vspace{-3mm}
{\begin{example}
Suppose a blockchain employs erasure coding for data storage using a Reed–Solomon scheme with parameters \((n = 6, k = 4, m = 2)\), where four data shards and two parity shards provide fault tolerance. 
A block \( B_3 \) is constructed as:
$
S_{\text{header}} = (3, \text{hash}(B_2), t_3, \text{root}_3, (k : 4, m : 2))
$
and
$
S_{\text{shards}} = \{B_3^{1}, B_3^{2}, B_3^{3}, B_3^{4}, B_3^{5}, B_3^{6}\}.
$
Here, \( B_3^{1} \)–\( B_3^{4} \) are data shards, and \( B_3^{5} \), \( B_3^{6} \) are parity shards generated through erasure coding.
\end{example}
}

\subsection{Erasure Code Storage}
 \vspace{-2mm}
Erasure code storage is an efficient data redundancy technology~\cite{balaji2018erasure}. By dividing the original data into multiple data blocks and generating redundant blocks, the original data can still be recovered through the remaining blocks when part of the data is lost or damaged~\cite{plank2005t1}. 
\begin{definition}[Erasure Code Storage]
An \emph{erasure code} is a data redundancy technique that encodes the original data in a set of encoded blocks to achieve fault tolerance in distributed storage systems. Formally, a \((n, k)\) erasure code encodes the \(k\) original data blocks into the \(n\) total blocks, including \(r = n - k\) redundant blocks. These \(n\) encoded blocks are distributed across different storage nodes. The system can tolerate the failure or loss of up to \(r\) blocks and still successfully reconstruct the original data.
The encoding process is represented as:
\begin{equation}
    C = G \cdot D
\end{equation}
where \(D \in \mathbb{F}^{k \times m}\) is the matrix of original data blocks, \(G \in \mathbb{F}^{n \times k}\) is the generator matrix, \(C \in \mathbb{F}^{n \times m}\) is the matrix of encoded data blocks, and \(\mathbb{F}\) is a finite field over which the encoding operations are performed.
\end{definition}


 \vspace{-4mm}

\subsection{Reed-Solomon Code}

Reed-Solomon (RS) codes~\cite{reed1960polynomial} are a class of maximum distance separable (MDS) erasure codes widely used in distributed storage and communication systems. RS codes operate over finite fields and are based on polynomial arithmetic.
\begin{definition}[Reed-Solomon Code]
Given a data vector of \(k\) elements from a finite field \(\mathbb{F}_q\), the data is treated as coefficients of a polynomial \(P(x)\) of degree less than \(k\). The encoding process evaluates this polynomial at \(n\) distinct points \(\{x_1, x_2, \dots, x_n\}\) in \(\mathbb{F}_q\), producing \(n\) codeword symbols:
\begin{equation}
    C_i = P(x_i), \quad \text{for } i = 1, 2, \dots, n
\end{equation}
where \(n > k\), and \(r = n - k\) is the number of redundant symbols.

\end{definition}
\section{HotBC}\label{sec:framework}
\subsection{HotBC Framework}
\begin{figure*}[t]
    \centering

    \includegraphics[width=1\textwidth,  keepaspectratio=true]{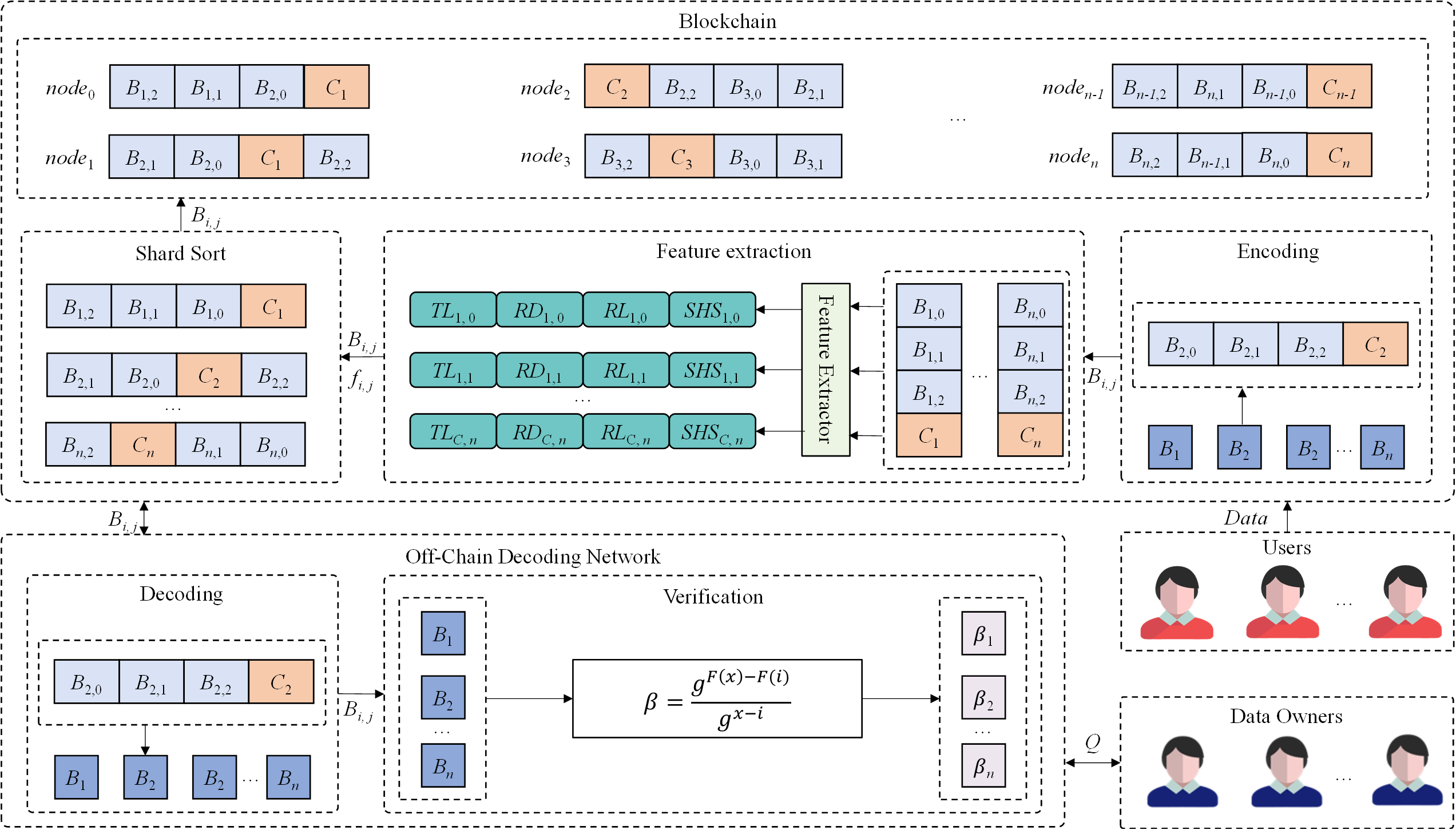}
    \caption{HotBC framework.}
    \label{fig:framework}
    \vspace{-5mm}
\end{figure*}

Fig.~\ref{fig:framework} shows the framework of HotBC. 
The framework consists of three parts: the application layer, the blockchain layer and the off-chain decoding network.

\noindent\textbf{Application layer.} The application layer includes owners and users. The owner can submit data to the blockchain layer, and the user can initiate data read requests.

\noindent\textbf{Blockchain layer.} In the blockchain network, when a data owner submits raw data, the blockchain peer first packages the raw data to generate a data block. Then, the peer applies Reed–Solomon coding to encode the block data and divides the original data into multiple data shards and redundant parity shards. 
After that, the data hotness features of each shard are extracted, and the extracted features, together with the corresponding shards, are transmitted to the shard transmission module.
According to the weights of the hotness features and the sorting algorithm, the sorting module dynamically ranks the shards and assigns priority scores to the highly hot shards.

\noindent\textbf{Off-chain decoding network.}In the off-chain decoding network, when a user sends a data read request, the nodes in the blockchain network send shard requests to the relevant nodes storing the required shards to coordinate the collection and transmission.
Upon receiving the shards, these shards are transmitted to the off-chain decoding network, where Reed–Solomon decoding reconstructs the original data.
The decoded data is then transmitted to the result verification network, where a polynomial-based proof is generated.
Both the decoded data and the proof are verified together without leaking the original data.
Finally, the verified reconstruction result is returned to the user, achieving secure and reliable data reading and verification.
\vspace{-2mm}
\subsection{Data Hotness Features}\label{Data hotness Feature}

In BFT-based storage systems, individual shards are encoded and stored across multiple nodes. Consequently, when a user requests a shard located deeper in the sequence, the system must sequentially traverse preceding shards, leading to significant access latency. 
By introducing a multi-dimensional data hotness evaluation mechanism, the framework quantifies the comprehensive hotness of each shard according to four hotness characteristics of the shard. These characteristics are derived from system logs and verification records and effectively capture the behavior, structure, and reliability characteristics of shards.
Each feature is defined as follows.

\begin{definition}
\textbf{Transaction Load (TL)} quantifies the dynamic access intensity of shard \( i \), incorporating both its access frequency and temporal recency within an observation window \( S \):
\begin{equation}
    TL_i = w_{AF} \cdot \frac{AF_i}{S} + w_{RF} \cdot e^{-\lambda (T_{current} - T_{last})}
\end{equation}
where \( AF_i \) denotes the total number of accesses to shard \( i \) within the interval \( S \), \( T_{last} \) represents the timestamp of its most recent access, and \( \lambda \) is the temporal decay coefficient. 
The parameters \( w_{AF} \) and \( w_{RF} \) are weight factors satisfying \( w_{AF} + w_{RF} = 1 \). 
In heat-sensitive systems such as cache management or dynamic erasure coding adjustment, 
a practical configuration is \( w_{AF}=0.7 \) and \( w_{RF}=0.3 \), which emphasizes access frequency while still accounting for temporal locality.
A higher \( TL_i \) indicates a shard with both high access frequency and strong temporal locality.
\end{definition}

\begin{definition}
\textbf{Redundancy (RD)} measures the degree of replication and fault tolerance of a shard across the blockchain network:
\begin{equation}
    RD_i = \frac{1}{N} \sum_{k=1}^{N} f_{ik}
\end{equation}
where \( f_{ik} \) is a binary indicator showing whether node \( k \) stores shard \( i \) (\( f_{ik} = 1 \)) or not (\( f_{ik} = 0 \)). 
A higher \( RD_i \) implies stronger data availability and fault tolerance.
\end{definition}

\begin{definition}
\textbf{Shard Health Status (SHS)} evaluates the verification reliability of shard \( i \) during on-chain or off-chain validation:
\begin{equation}
    SHS_i = 1 - \frac{N_{e,i}}{T_{e,i}}
\end{equation}
where \( N_{e,i} \) and \( T_{e,i} \) denote the number of failed and total verification attempts for shard \( i \), respectively. 
A higher \( SHS_i \) value represents better data integrity.
\end{definition}

\begin{definition}
\textbf{Node Reputation (NR)} reflects the overall trustworthiness of the node set storing shard \( i \):
\begin{equation}
    NR_i = \frac{1}{M_i}\sum_{j=1}^{M_i} R_j
\end{equation}
where \( R_j \in [0,1] \) is the reputation score of node \( j \) and \( M_i \) is the number of nodes storing shard \( i \). 
A higher \( NR_i \) indicates that the shard resides on more credible nodes, providing stronger reliability and stability guarantees.
\end{definition}

\noindent

The four features — \textit{TL}, \textit{RD}, \textit{SHS}, and \textit{NR} — jointly form a multidimensional representation of data shard hotness.
They collectively characterize access dynamics, redundancy robustness, integrity reliability, and hosting trustworthiness, enabling storage optimization without any loss of information~\cite{li2020compression,li2021trace}.

\vspace{-2mm}
\subsection{Feature-based Shard Sorting Algorithm}

Based on the features introduced in Section~\ref{Data hotness Feature}, we design a feature-based shard sorting algorithm, comprising three main steps: (i) feature normalization and preprocessing, (ii) priority score calculation, and (iii) sorting and output.

\vspace{-4mm}
\subsubsection{Feature Normalization and Preprocessing}
To ensure that all four features (\textit{TL}, \textit{RD}, \textit{SHS}, and \textit{NR}) are comparable, min-max normalization is applied to scale each feature into the range $[0,1]$. 
This step eliminates the impact of differing magnitudes or units, enabling balanced feature weighting.

For a specific feature $x \in \{\textit{TL}, \textit{RD}, \textit{SHS}, \textit{NR}\}$, 
the normalized value of shard $s$ is computed as:
\begin{equation}
\textit{shard.}x_{\textit{norm}} = \frac{\textit{shard.}x}{\max(x \text{ for all shards})}
\end{equation}

These normalized values ensure that the subsequent scoring process accurately reflects 
the relative importance of each shard without bias toward features with larger scales.
\vspace{-4mm}
\subsubsection{Priority Score Calculation}

After normalization, a \textbf{Priority Score (PS)} is computed for each shard using a weighted linear combination of the four normalized features:
\begin{equation}
\textit{shard.PS} = \sum_{i=1}^{4} x_i w_i
\end{equation}
where
\begin{equation}
x = (x_{\textit{TL}}, x_{\textit{RD}}, x_{\textit{SHS}}, x_{\textit{NR}}), \quad 
w = (w_{\textit{TL}}, w_{\textit{RD}}, w_{\textit{SHS}}, w_{\textit{NR}})
\end{equation}
and $\sum_i w_i = 1$. 
We determine the best weights by performing data training on the collected workload dataset. The best configuration obtained from the training set is as follows.
$
(w_{\textit{TL}}, w_{\textit{RD}}, w_{\textit{SHS}}, w_{\textit{NR}}) = (0.60,\, 0.20,\, 0.08,\, 0.12)
$
This setting assigns the highest importance to dynamic access behavior, ensuring that shards with high frequency and recency of access receive priority for caching or erasure-code reallocation.

\vspace{-4mm}
\subsubsection{Sorting and Output}

Finally, all shards are sorted in descending order of their computed priority scores:
\begin{equation}
\textit{sorted\_shards} \gets \textit{sort(shards, key=shard.PS, reverse=True)}
\end{equation}

This sorting determines the order in which shards are accessed, replicated, or encoded.  
The sorting process adopts an efficient comparison-based method with $O(n \log n)$ complexity, ensuring scalability.  

\vspace{-3mm}
\subsection{Off-Chain Decoding Network}
\vspace{-1mm}
\label{offchain-decoding}
The Off-Chain Decoding Network (ODN) is responsible for data reconstruction and verification outside the blockchain.  
Given a coded dataset stored in multiple shards, each storage node $N_i$ holds a sharding $f_i$ that corresponds to a specific evaluation of an encoding polynomial $F(x)$ at $x = i$.  
We assume the off-chain decoding network operates under semi-honest adversaries, where correctness of decoding is verifiable through polynomial commitments.

\begin{definition}[Polynomial Encoding]
Let $M = (m_0, m_1, \dots, m_{k-1})$ be the $k$-symbol original message.  
The encoding polynomial is defined as:
\begin{equation}
    F(x) = m_0 + m_1x + m_2x^2 + \dots + m_{k-1}x^{k-1}.
\end{equation}

Each encoded shard is computed as:
\begin{equation}
    f_i = F(s_i), \quad \text{for } i = 1, 2, \dots, n,
\end{equation}
where $s_i$ denotes the unique evaluation point assigned to node $N_i$.

\end{definition}

Each storage node generates a commitment for its shard:
\begin{equation}
    \pi_i = g^{f_i},
\end{equation}
where $g$ is the system generator in a cyclic group of prime order $p$.  
These commitments form a collective proof set $\Pi = \{\pi_1, \pi_2, \dots, \pi_k\}$.

To guarantee correctness, the client collects at least $k$ shards $\{f_1, f_2, \dots, f_k\}$ and performs Lagrange interpolation to reconstruct the original message polynomial $F(x)$:
\begin{equation}
    F(x) = \sum_{i=1}^k f_i \prod_{\substack{1 \le j \le k \\ j \ne i}} \frac{x - s_j}{s_i - s_j}.
\end{equation}
Once $F(x)$ is recovered, the original data $M = F(0)$ can be decoded.



\vspace{-3mm}
\subsection{Security Analysis}
\vspace{-1mm}
{
We assume that at most $f$ nodes are corrupted and that the polynomial commitment is binding. Since HotBC uses an $(n,k)$ erasure-coded model with $n \geq k+2f$, the system can still recover data from at least $k$ valid shards even when Byzantine nodes return incorrect or unavailable shards.

For each returned shard $f_i$, HotBC verifies its commitment by checking
$
\pi_i \stackrel{?}{=} g^{f_i}.
$
Similarly, if an off-chain decoder returns a forged result, it will be inconsistent with the verified shards and rejected during reconstruction checking. Therefore, Byzantine nodes may delay responses, but they cannot make HotBC accept incorrect decoded data.
}

\vspace{-3mm}
\section{Experiments}\label{sec:experiments}
\vspace{-3mm}
\subsection{Experimental Settings}
\vspace{-1mm}
\noindent\textbf{Implementation details.} 
The experimental environment is configured with an $M_2$ Pro processor, 16 GB of RAM, and macOS 14.
The blockchain peers are built in the tendermint\footnote{\url{https://tendermint.com/}}. 
We use BFT (Byzantine Fault Tolerance) as the consensus mechanism and LevelDB as the underlying database.
Since the performance improvements mainly stem from our algorithmic design, network latency has negligible impact on the evaluation results.

\noindent\textbf{Dataset.} 
We use the Twemcached dataset~\cite{yang2021large} and Ethereum~\cite{wood2014ethereum} to simulate the write and read requests in our erasure-coded blockchain system. 
In addition, we adopt the YCSB benchmark~\cite{cooper2010benchmarking} as a training set to learn the optimal weights of the four hotness features used for shard prioritization.

\noindent\textbf{Baselines.}
{
we compare HotBC scheme with four representative and state-of-the-art methods in order to compare with existing blockchain storage frameworks: Fully Replicated Storage, BFT-Store~\cite{qi2020bft}, PartitionChain~\cite{du2021partitionchain}, and Dynamic-EC~\cite{zhang2025dynamic}.Among them, Dynamic-EC~\cite{zhang2025dynamic} is the latest contrast scheme added~later. 
}

\vspace{-2mm}
\vspace{-2mm}
\subsection{Performance Analysis}
\vspace{-2mm}
{
The evaluation metrics include block storage overhead(BSO), block storage capacity(BSC), block write latency(BWL), block read latency(BRL), block write throughput(BWT), block read throughput(BRT). The experiments were performed under different network scales with $4$, $8$, $12$, $16$, $20$ and  $40$ nodes.
}
\vspace{-5.5mm}

\subsubsection{Storage efficiency.}

\begin{figure}[t]
    \centering
    \includegraphics[width=0.92\columnwidth, height=0.05\columnwidth]{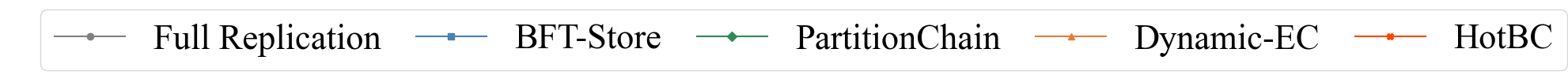}\par

    \begin{subfigure}[b]{0.23\linewidth}
        \includegraphics[width=\textwidth]{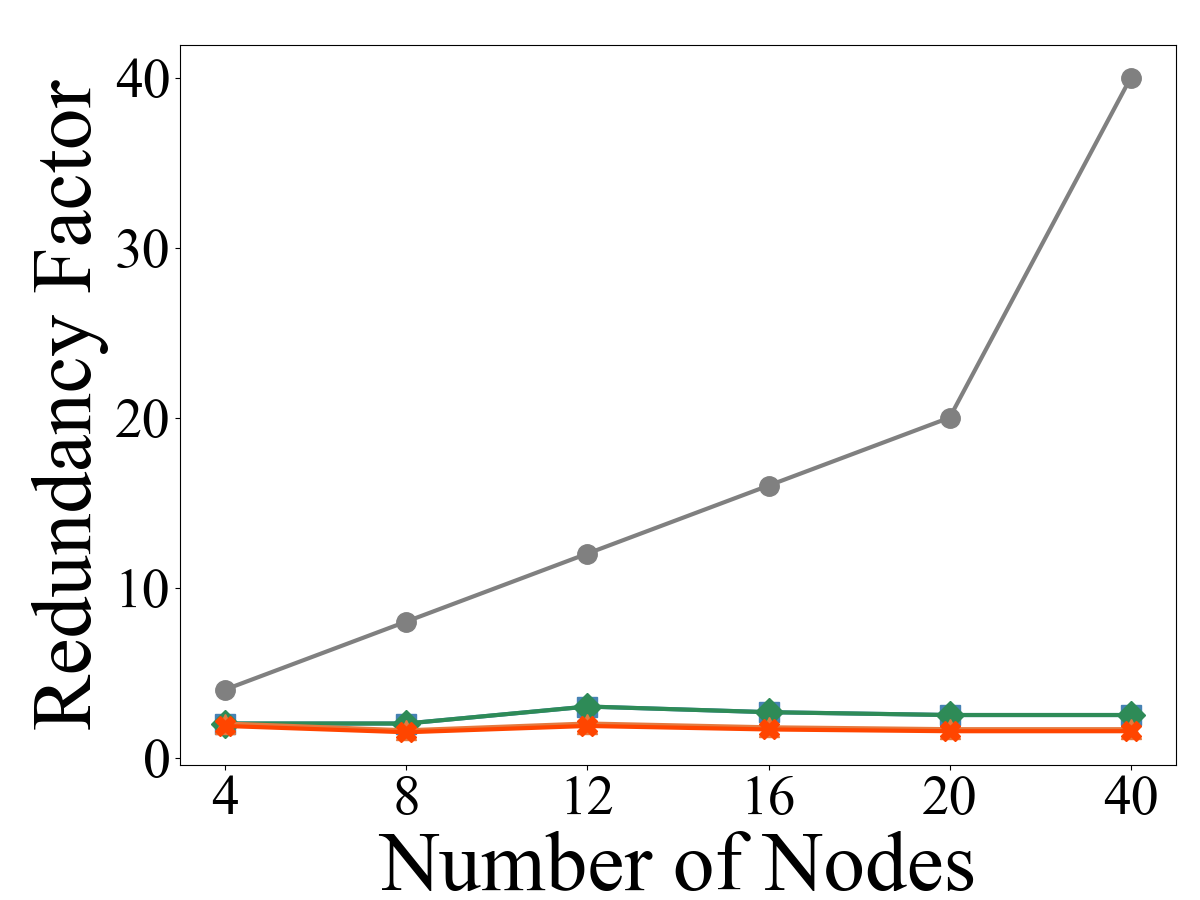}
        \caption{BSOT}
    \end{subfigure}\hfill
    \begin{subfigure}[b]{0.23\linewidth}
        \includegraphics[width=\textwidth]{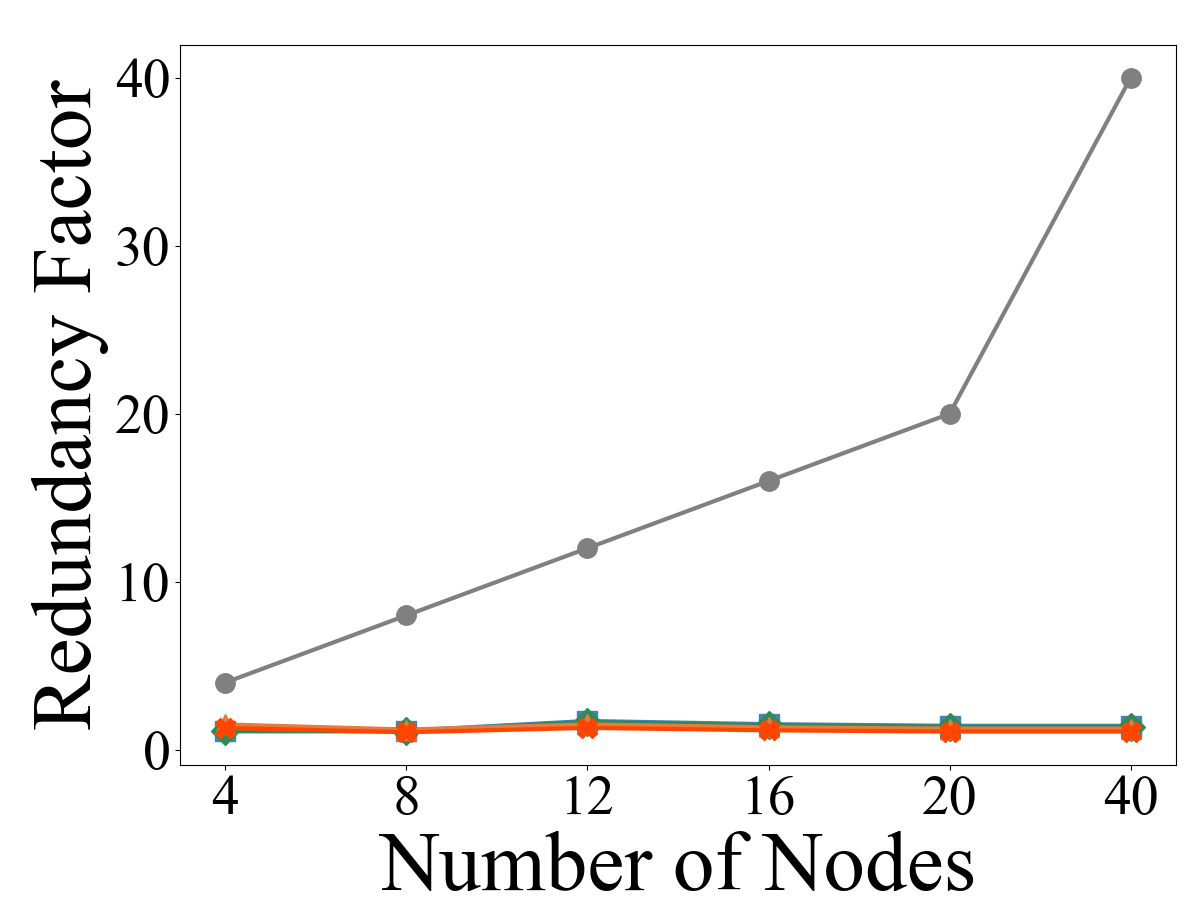}
        \caption{BSOE}
    \end{subfigure}\hfill
    \begin{subfigure}[b]{0.23\linewidth}
        \includegraphics[width=\textwidth]{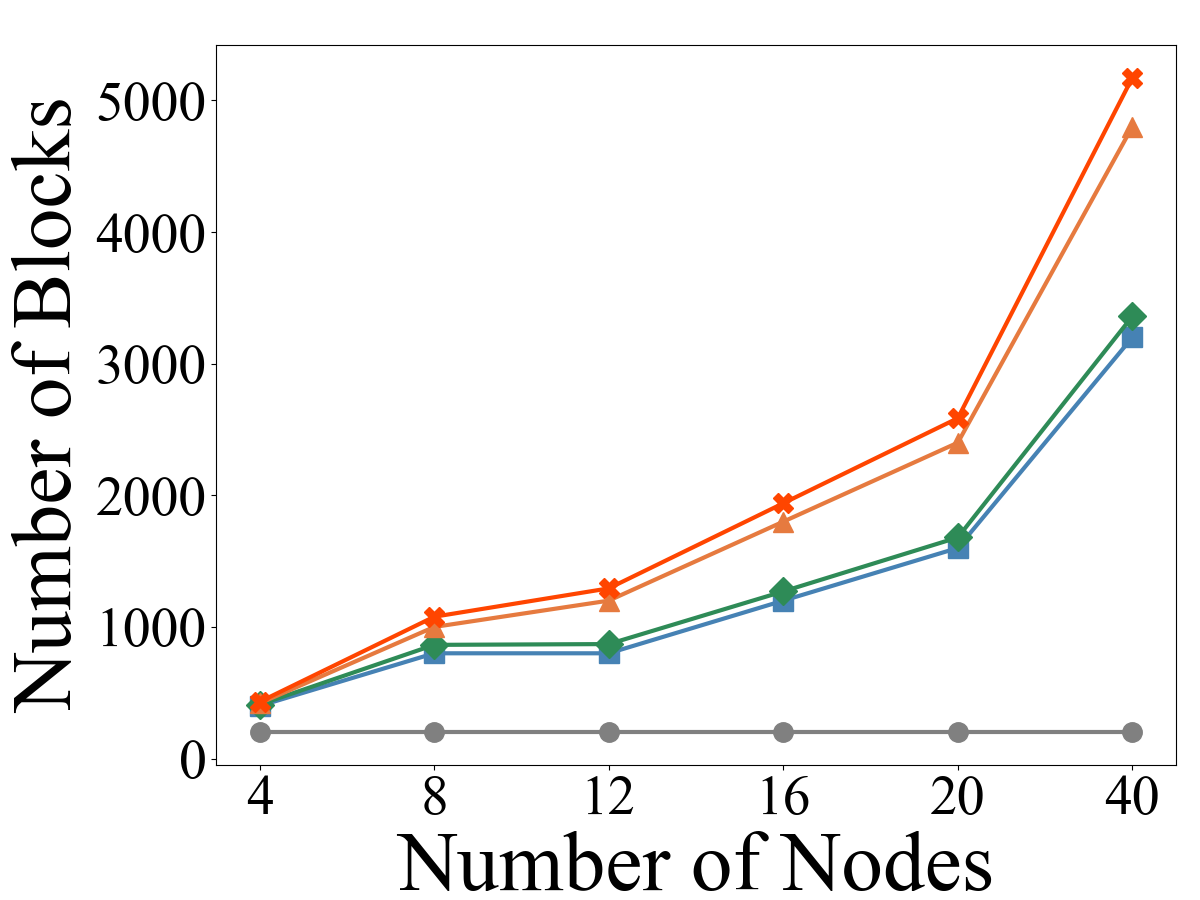}
        \caption{BSCT}
    \end{subfigure}\hfill
    \begin{subfigure}[b]{0.23\linewidth}
        \includegraphics[width=\textwidth]{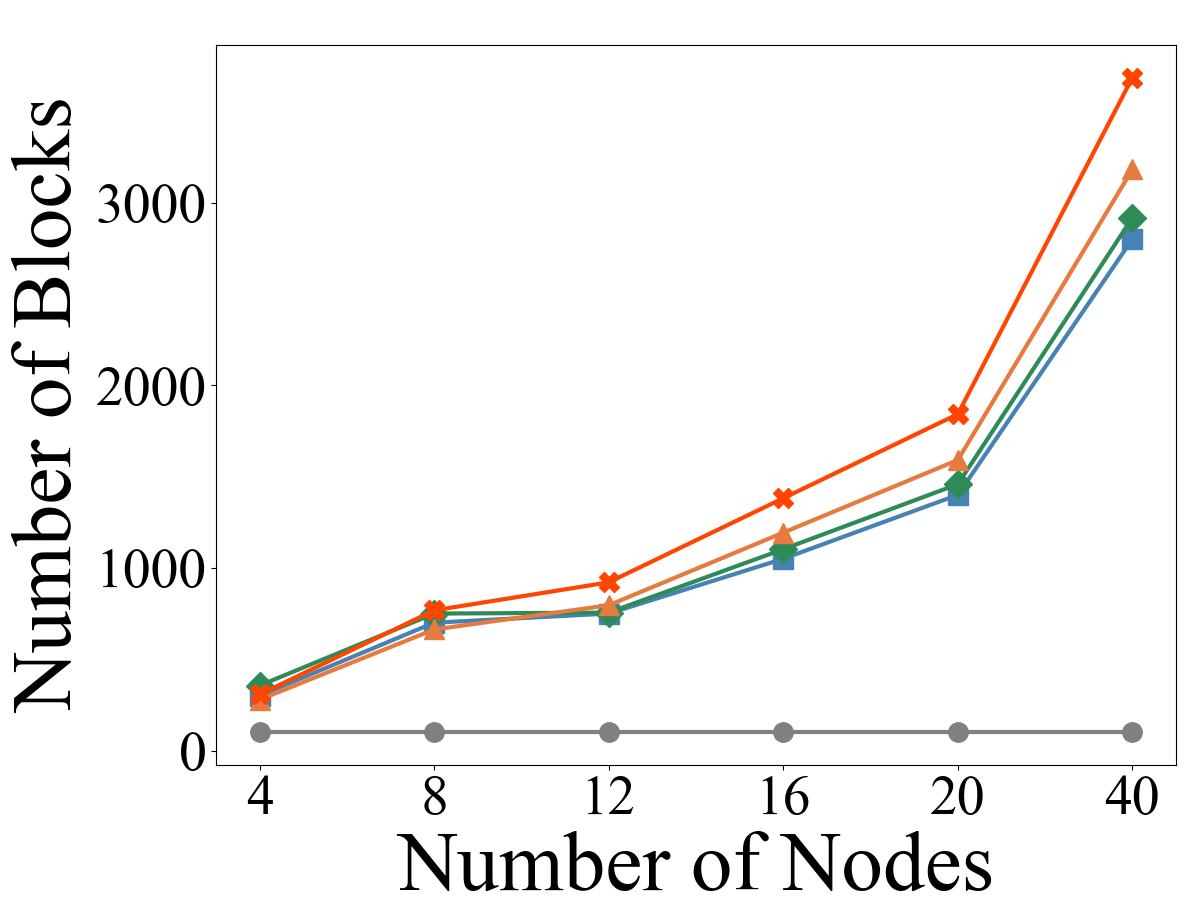}
        \caption{BSCE}
    \end{subfigure}
    \vspace{-2mm}
    \caption{Storage Efficiency}
    \label{fig:bso_bsc}
    \vspace{-2.5mm}
\end{figure}

Fig.~\ref{fig:bso_bsc}(a) and (b) show the block storage overhead on Twemcached and Ethereum datasets, while (c) and (d) show the block storage capacity. HotBC's effective storage capacity grows faster with more nodes than existing strategies, because its dynamic hotness-aware shard optimization adaptively prunes cold and redundant fragments to maximize storage utilization. Meanwhile, its block storage overhead remains nearly constant, outperforming the best baseline Dynamic-EC by 10–14\%. This stems from the shard hotness management that delays or removes cold shards and prioritizes hotter ones, yielding a more efficient storage layout.


\begin{figure}[t]
    \centering
    \includegraphics[width=0.92\linewidth]{figures/Fig_1.png}\par

    \begin{subfigure}[b]{0.23\linewidth}
        \includegraphics[width=\textwidth]{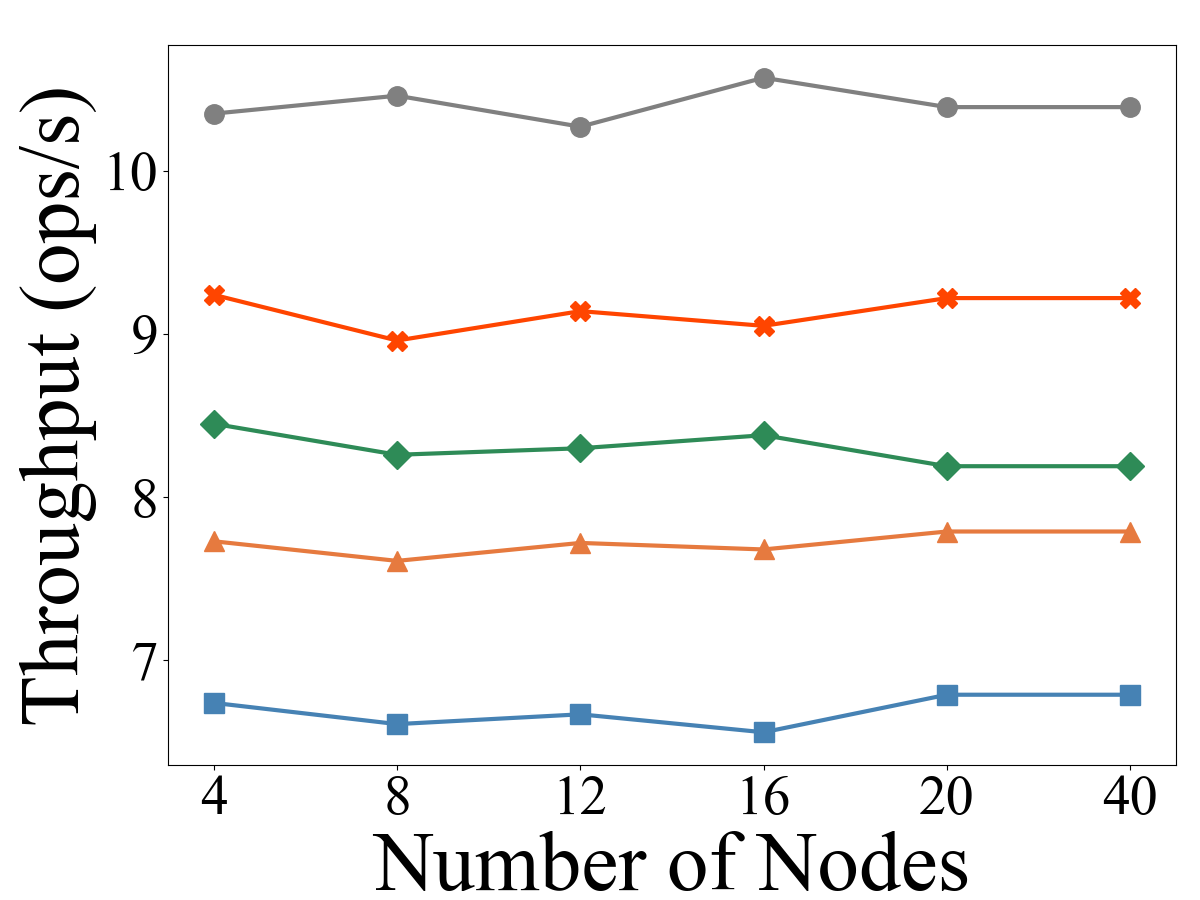}
        \caption{BWTT}
    \end{subfigure}\hfill
    \begin{subfigure}[b]{0.23\linewidth}
        \includegraphics[width=\textwidth]{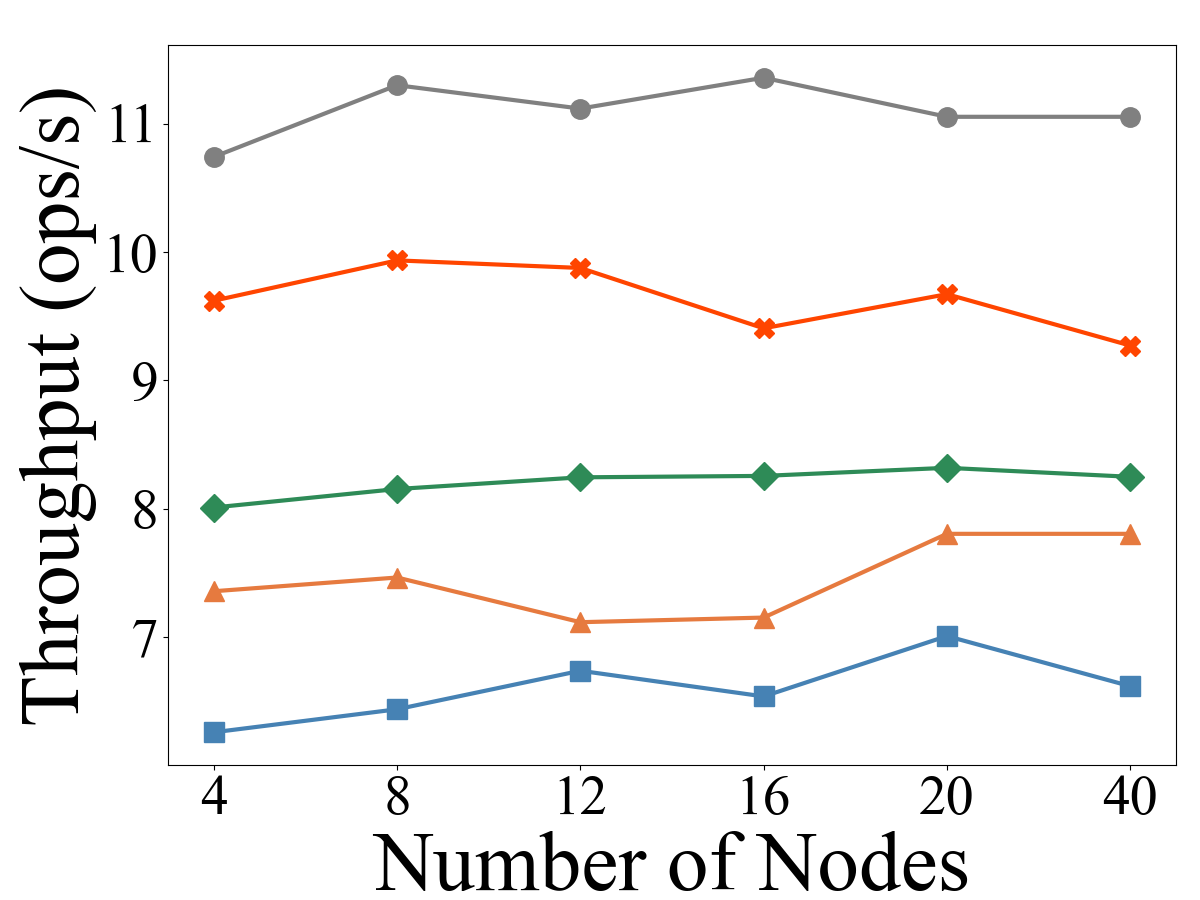}
        \caption{BWTE}
    \end{subfigure}\hfill
    \begin{subfigure}[b]{0.23\linewidth}
        \includegraphics[width=\textwidth]{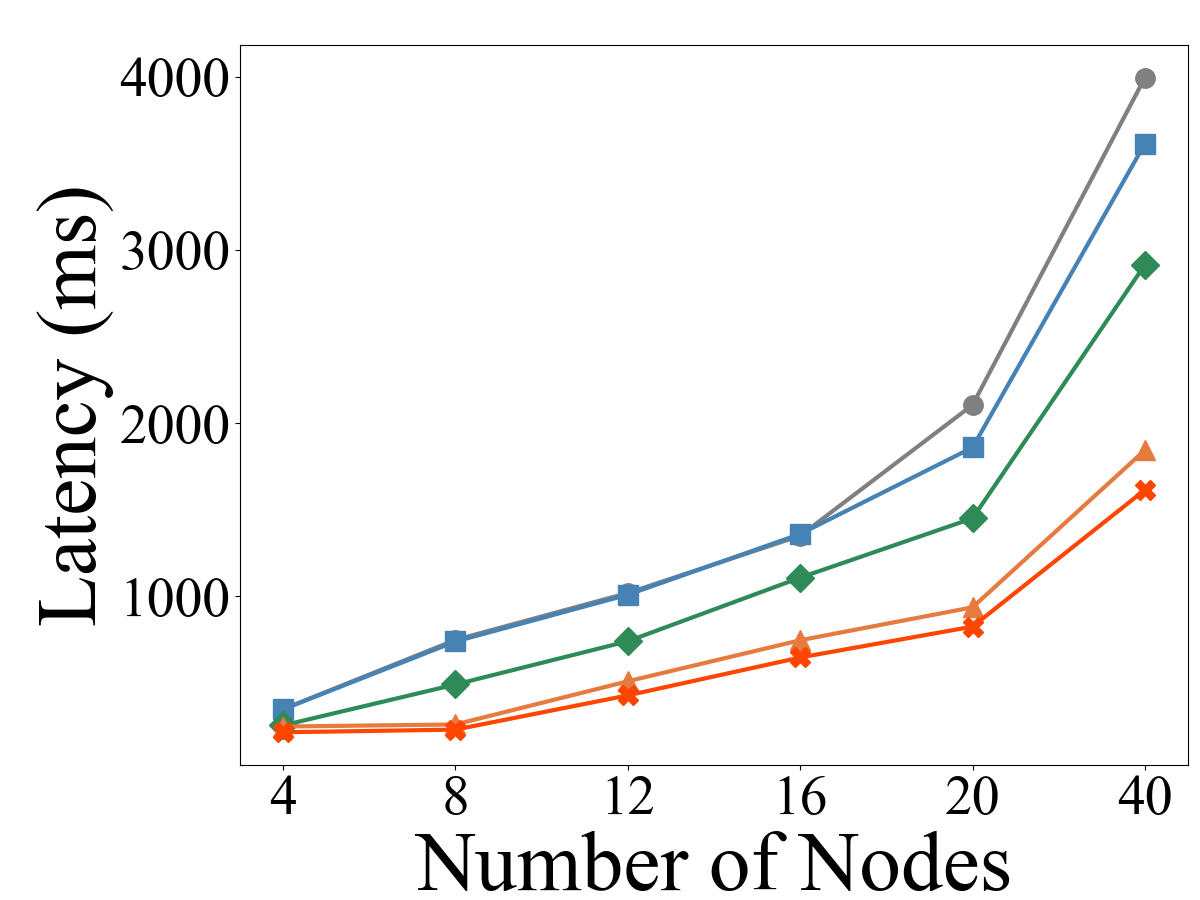}
        \caption{BWLT}
    \end{subfigure}\hfill
    \begin{subfigure}[b]{0.23\linewidth}
        \includegraphics[width=\textwidth]{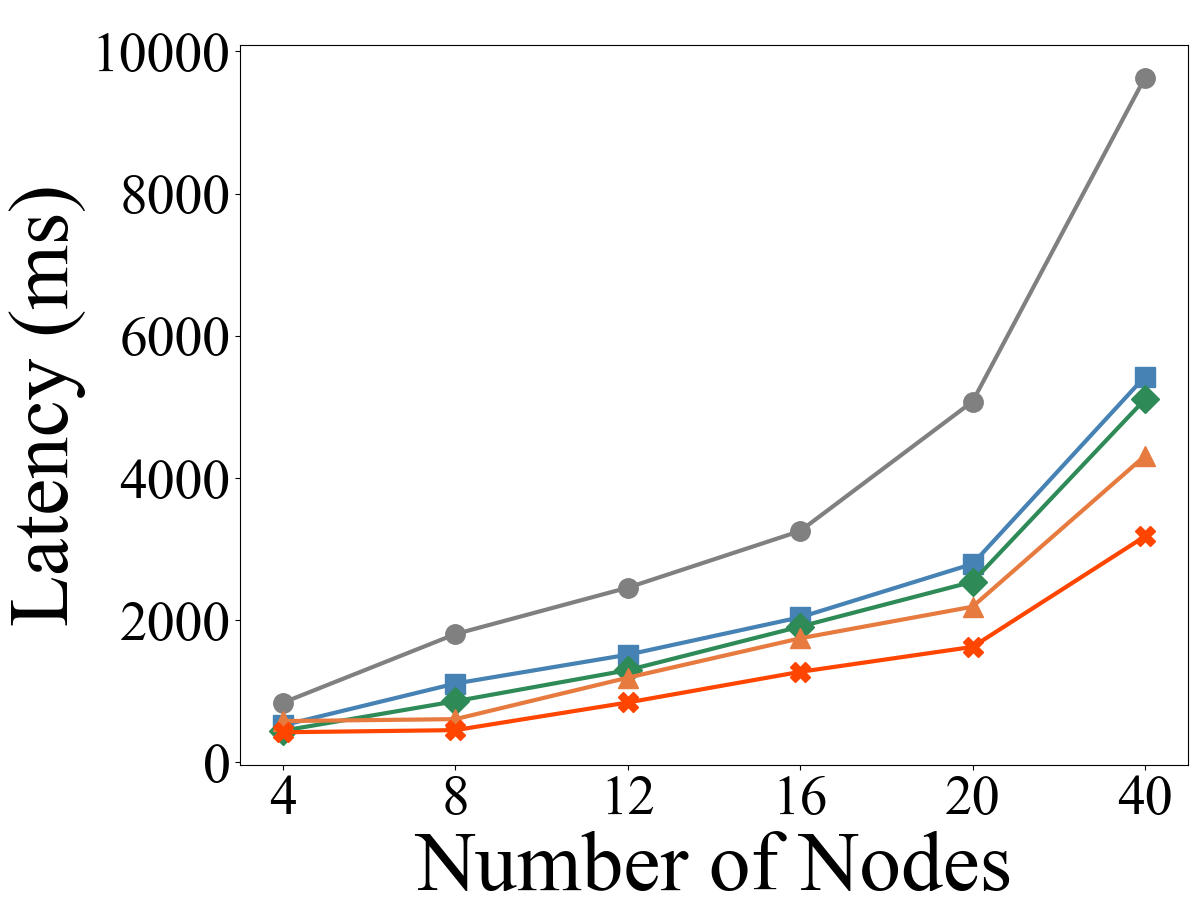}
        \caption{BWLE}
    \end{subfigure}
    \vspace{-2mm}
    \caption{Block Write.}
    \label{fig:bwl_bwt}
    \vspace{-6mm}
\end{figure}

\vspace{-5.5mm}
\subsubsection{Latency and throughput.}
Fig.~\ref{fig:bwl_bwt}(a) and (b) depict the block write latency on Twemcached and Ethereum datasets , while (c) and (d) show block write throughput. Full replication incurs the highest latency and lowest throughput because every write updates all replicas, causing maximal I/O, network, and queuing overhead. Excluding full replication, HotBC achieves the lowest write latency and substantially higher throughput than BFTStore, PartitionChain, and Dynamic-EC. This stems from synergistic hotness-aware optimization: shards with higher {TL} are prioritized for encoding and commit, allocating more I/O to hot data and deferring cold shards; adaptive adjustment of RD reduces redundant writes across nodes, lowering latency; {SHS} ensures the reliability of frequently accessed shards, preventing re-verification overhead from corrupted data; and {NR} biases storage scheduling toward trustworthy nodes, improving transmission stability and reducing consensus delays.



\begin{figure}[t]
    \centering
    \includegraphics[width=0.92\linewidth]{figures/Fig_1.png}\par
    \begin{subfigure}[b]{0.23\linewidth}
        \includegraphics[width=\textwidth]{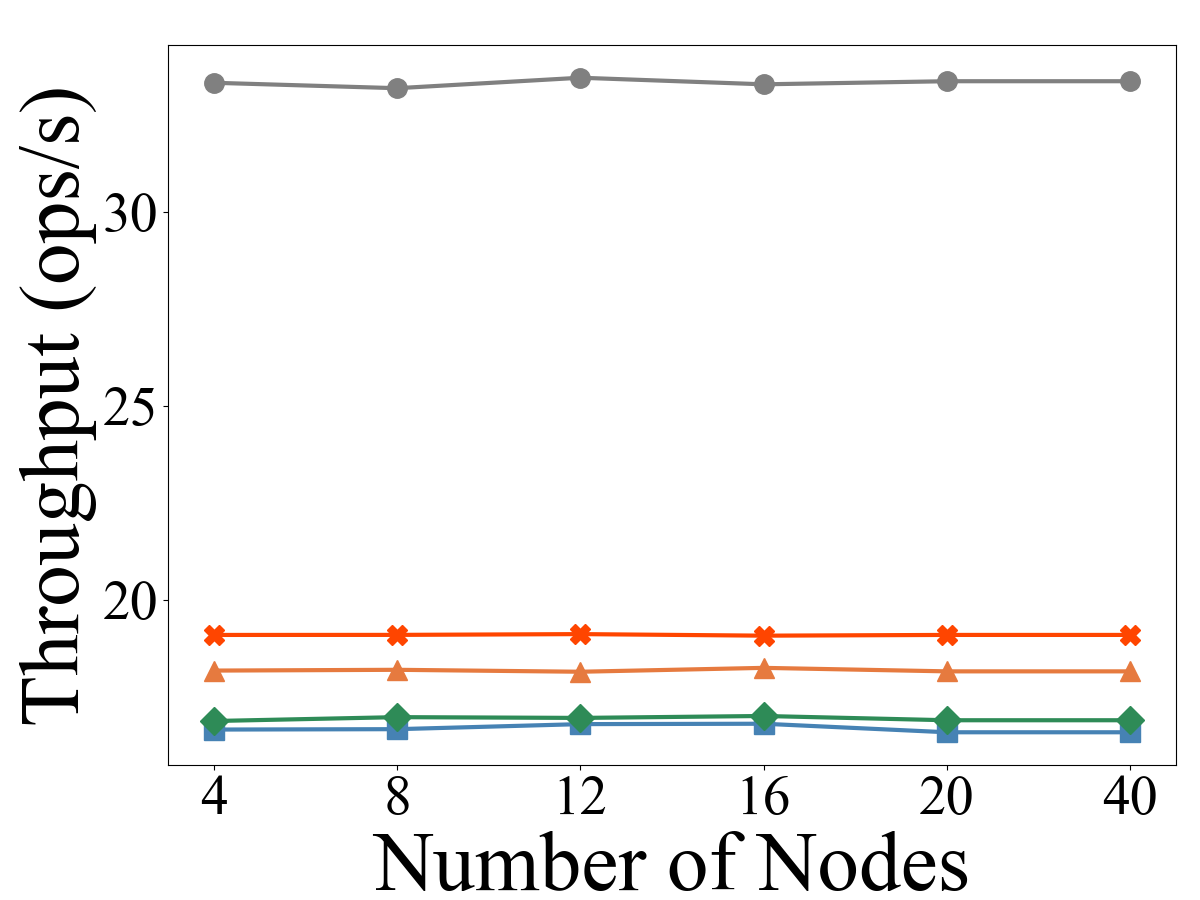}
        \caption{BRTT}
    \end{subfigure}\hfill
    \begin{subfigure}[b]{0.23\linewidth}
        \includegraphics[width=\textwidth]{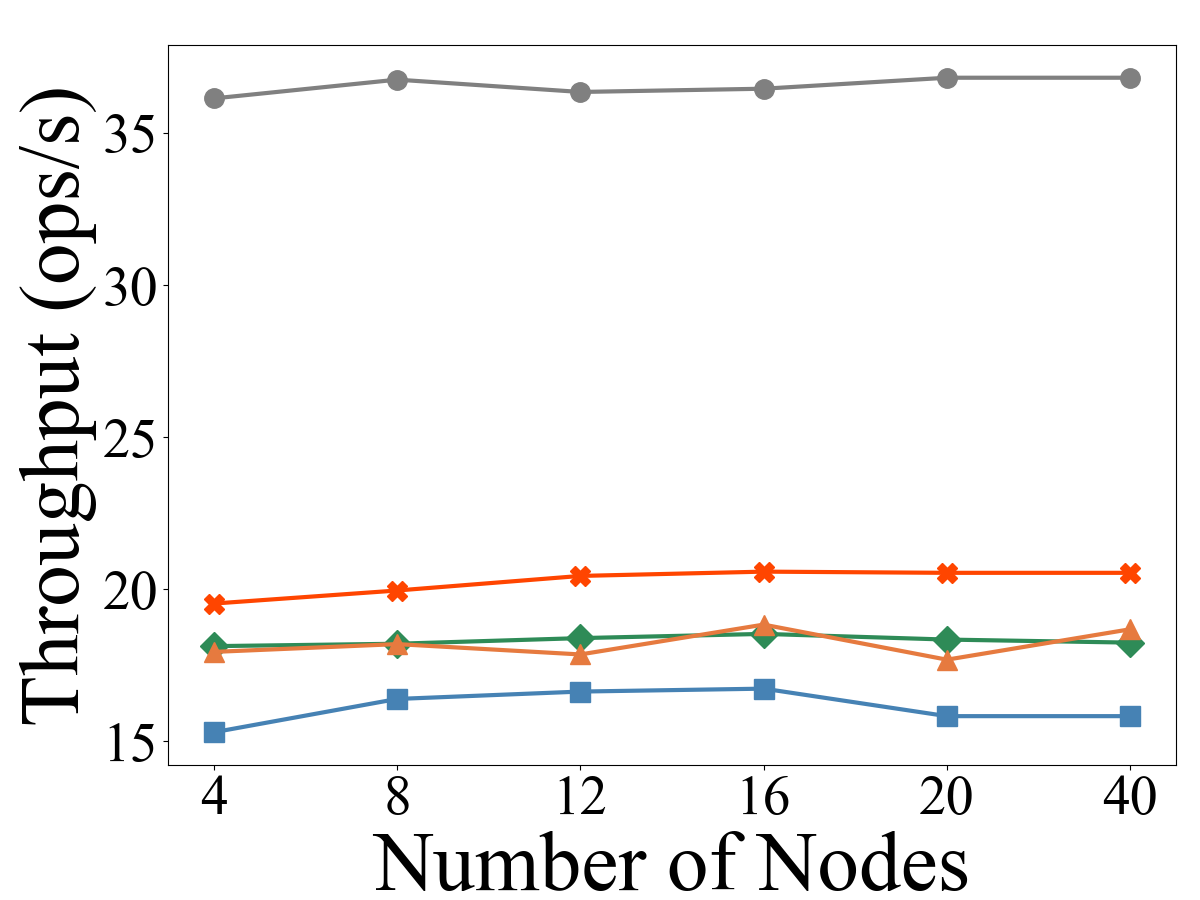}
        \caption{BRTE}
    \end{subfigure}\hfill
    \begin{subfigure}[b]{0.23\linewidth}
        \includegraphics[width=\textwidth]{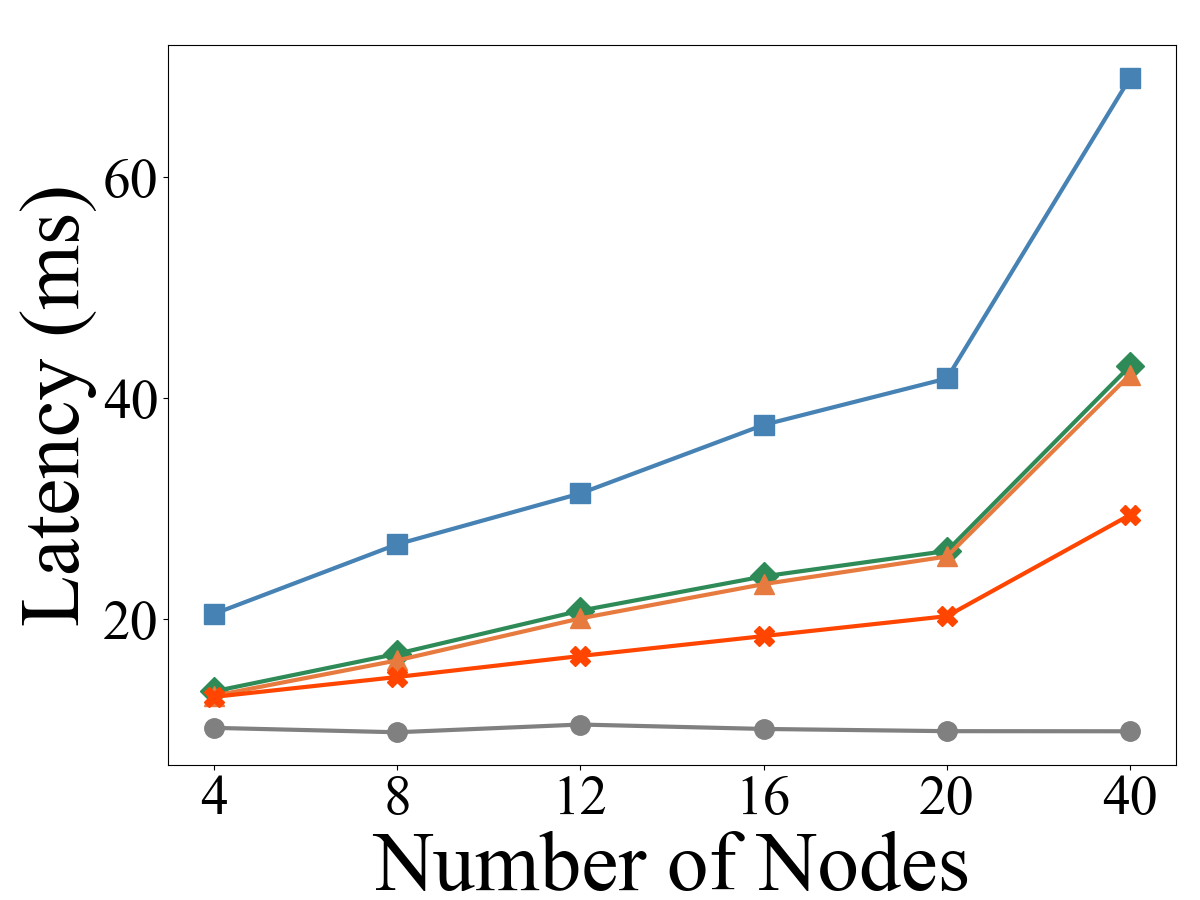}
        \caption{BRLT}      
    \end{subfigure}\hfill
    \begin{subfigure}[b]{0.23\linewidth}
        \includegraphics[width=\textwidth]{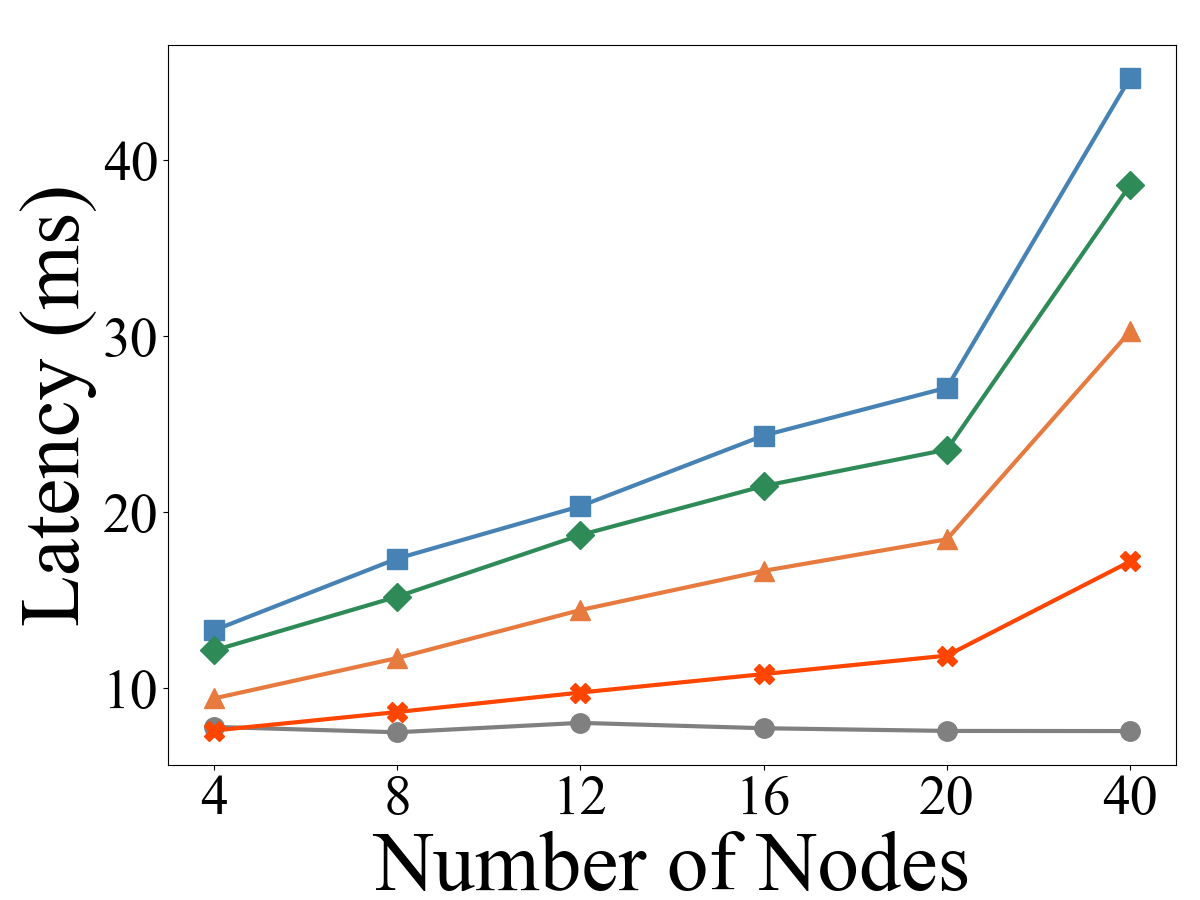}
        \caption{BRLE}
    \end{subfigure}
    \vspace{-2mm}
    \caption{Block Read.}
    \label{fig:brl_brt}
    \vspace{-4.5mm}
\end{figure}

Fig.~\ref{fig:brl_brt}(a), (b), (c) and (d)depict the block read throughput and latency under different blockchain node numbers, respectively. Similarly, in terms of read performance, HotBC achieves lower block read latency and higher throughput than BFTStore, PartitionChain, and Dynamic-EC, while full replication remains the theoretical upper bound due to local decoding. This is because HotBC leverages off-chain decoding and polynomial-based verification, allowing it to validate and reconstruct shards efficiently, while its heat-driven shard management reduces cold data access and enhances cache locality during read operations.

\vspace{-4mm}
\subsection{Extended Evaluation and Robustness Analysis}
\vspace{-1.7mm}

\begin{figure}[t]
    \centering
    \captionsetup[subfigure]{font=footnotesize}
    \begin{subfigure}[b]{0.32\linewidth}
        \includegraphics[width=\textwidth]{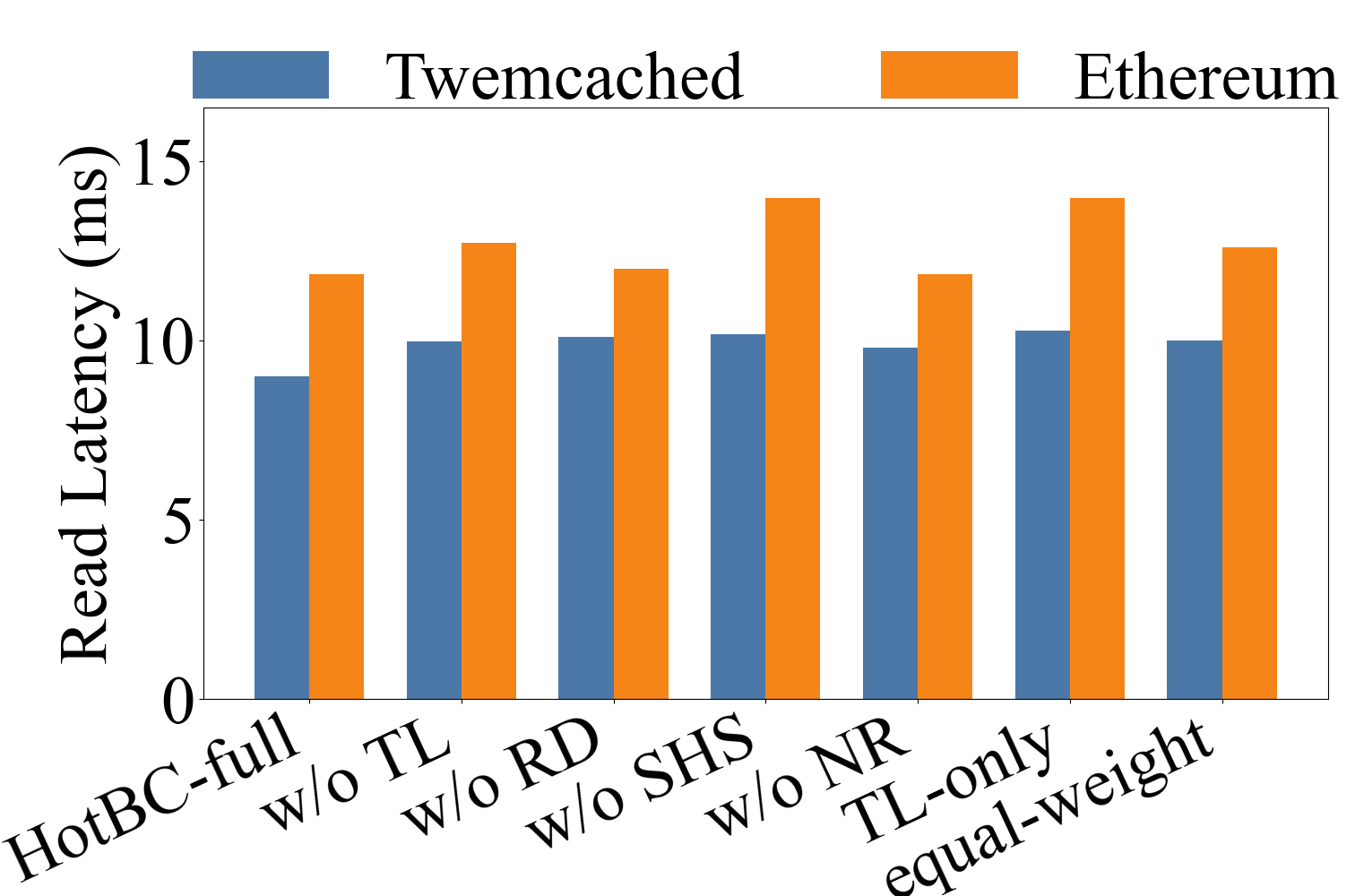}
        \caption{Feature Ablation}
    \end{subfigure}
    \hfill
    \begin{subfigure}[b]{0.32\linewidth}
        \includegraphics[width=\textwidth]{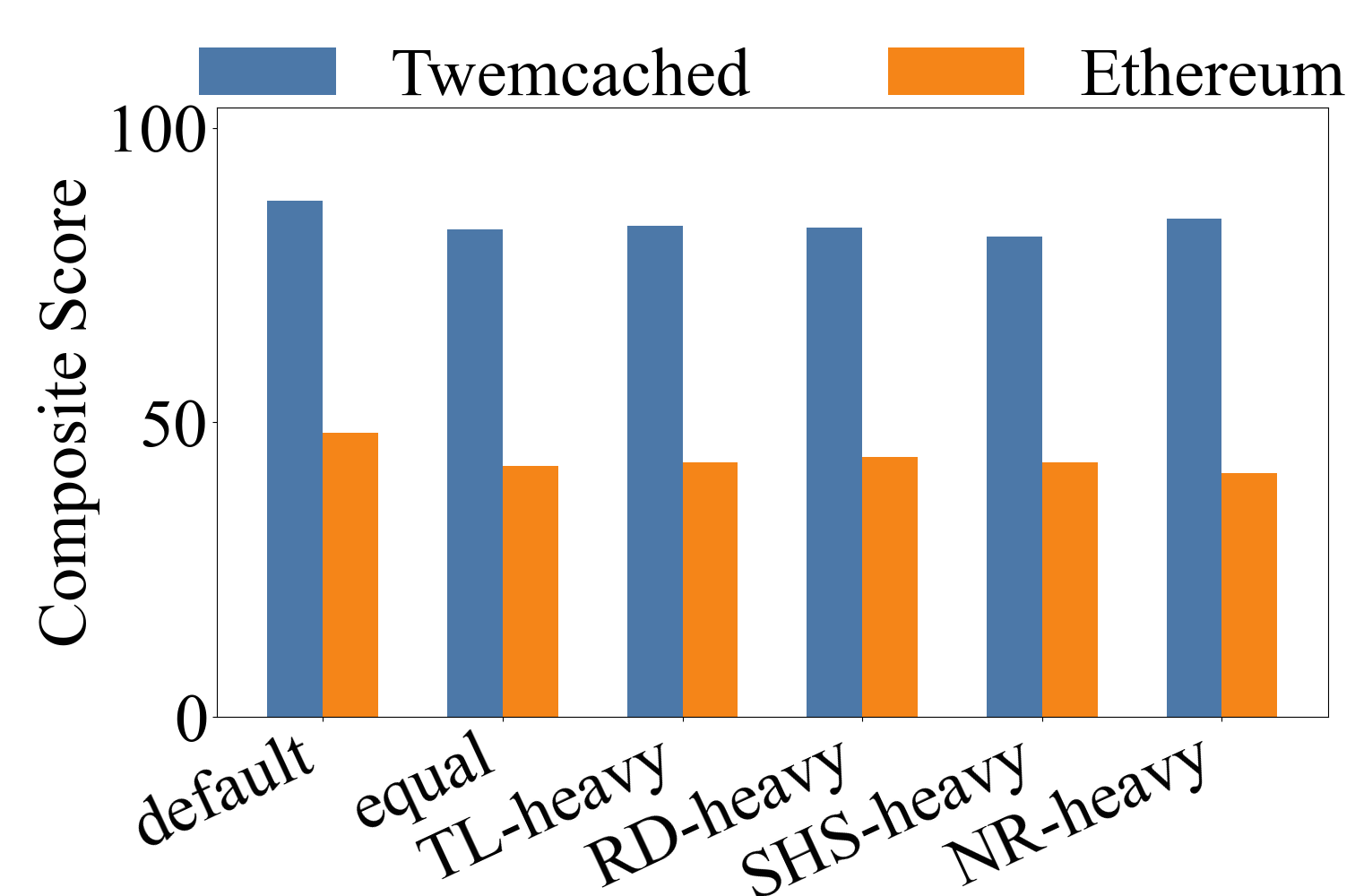}
        \caption{Weight Selection}
    \end{subfigure}
    \hfill
    \begin{subfigure}[b]{0.32\linewidth}
        \includegraphics[width=\textwidth]{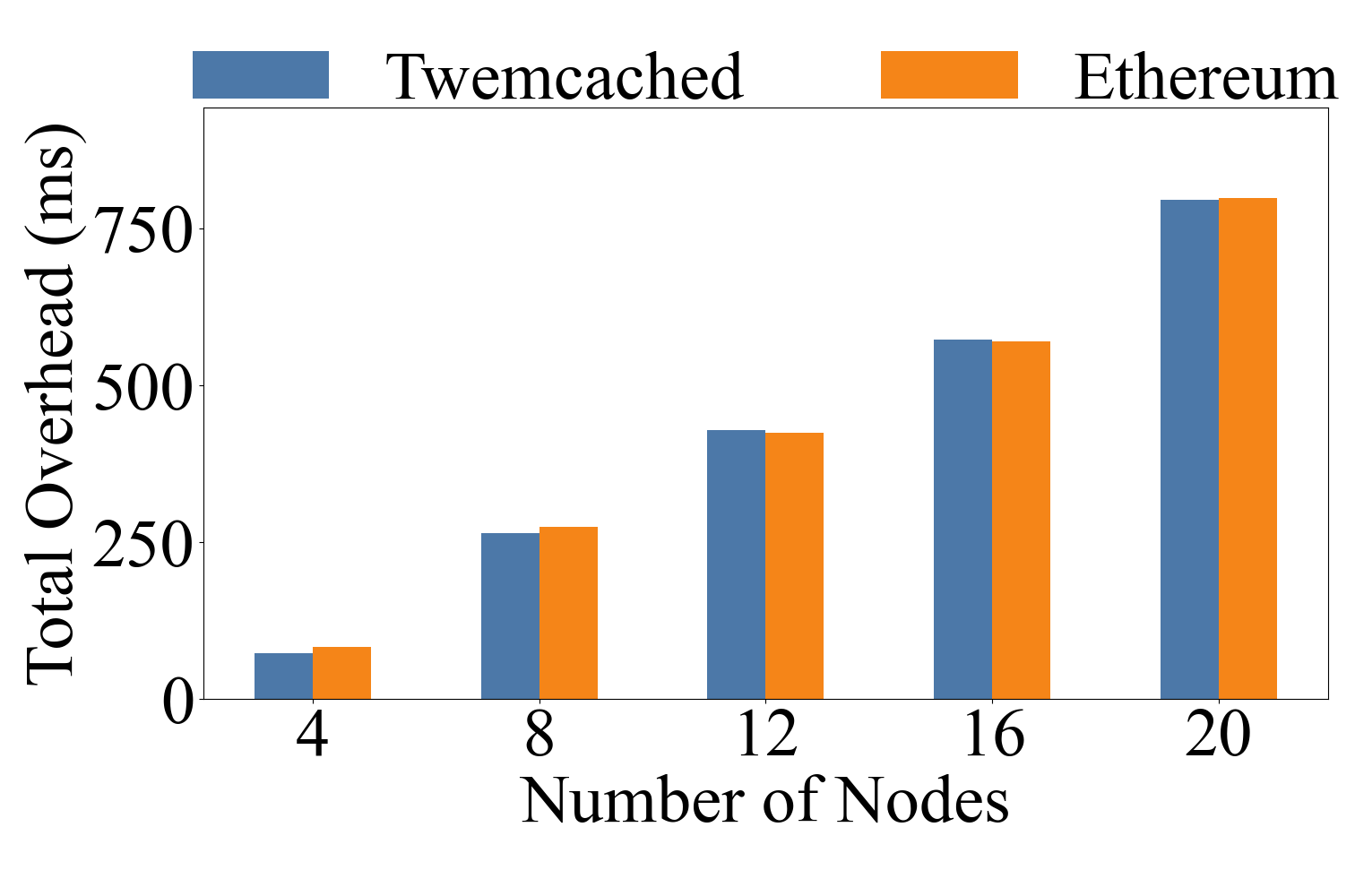}
        \caption{Verification Overhead}
    \end{subfigure}
    \vspace{-2mm}
    \caption{Extended Evaluation Analysis}
    \label{fig:revision_analysis}
    \vspace{-7mm}
\end{figure}
{
Fig.~\ref{fig:revision_analysis} further validates HotBC through feature ablation, weight selection and  verification overhead quantification. The ablation results show that the full HotBC configuration achieves the best overall performance, while removing individual features degrades either read or write efficiency. This indicates that TL, SHS, and NR capture complementary aspects of shard access intensity, integrity reliability, and node trustworthiness. Fig.~\ref{fig:revision_analysis}(b) further shows that the learned weight setting is more effective than manually assigned or equal weights, because it better matches the actual workload distribution. As shown in Fig.~\ref{fig:revision_analysis}(c), the verification overhead remains lightweight compared with decoding, since HotBC only checks compact polynomial proofs instead of repeating full reconstruction on-chain.

HotBC is also robust under stressful access patterns. In cross-shard access, increasing the shard span from $1$ to $8$ and touched nodes from $2$ to $16$ raises read latency only from $11.84$ ms to $14.06$ ms, with throughput at $35.37$ ops/s. Under Zipf-1.6 and hotspot migration workloads, HotBC achieves $10.13$ ms/$434.34$ ops/s and $10.61$ ms/$41.36$ ops/s, respectively, showing stable performance under skewed and shifting requests.


 }

\vspace{-4.5mm}
\section{Conclusion}\label{sec:conclusion}
\vspace{-2.7mm}

We propose HotBC, a data hotness–aware blockchain storage mechanism that organizes data based on hotness features while incorporating off-chain offloading. First, HotBC ranks the feature extraction of the shards, thus avoiding traversing additional shards. Second, the computational pressure on nodes is reduced by off-chain offloading. 
Experimental results show that the proposed mechanism is superior to the existing BFT storage mechanism in terms of 
{storage overhead and computational complexity.} In future research, it is of interest to extend HotBC to support cross-shard data access, dynamic shard reconfiguration, and verifiable query processing, enabling more flexible blockchain data~management.

\vspace{1.3mm}
\noindent\textbf{Acknowledgement.} The work is supported by Funds for Local Scientific and Technological Development under the Guidance of the Central Government \allowbreak 
2026JH6/100400020, National Natural Science Foundation of China (62432003, 92567205) and the Fundamental Research Funds for the Central Universities (N25BJD013).

\vspace{-4.5mm}
\bibliographystyle{spmpsci_unsrt}
\bibliography{reference}

\end{document}